\pdfoutput=1
\documentclass[conference,9pt,letterpaper]{IEEEtran}

\usepackage{cite}
\usepackage{amsmath,amssymb}
\usepackage{graphicx,booktabs,xcolor}
\usepackage{xspace}
\usepackage{tcolorbox}
\tcbuselibrary{skins}
\usepackage{pgfplots}
\pgfplotsset{compat=1.16}
\usepgfplotslibrary{groupplots}
\usetikzlibrary{calc}
\usepackage{textcomp}
\usepackage{array}

\usepackage{microtype}
\usepackage{xurl}
\usepackage{fancyhdr}
\definecolor{arxivBlue}{HTML}{1B4F72}
\usepackage[colorlinks=true,linkcolor=arxivBlue,citecolor=arxivBlue,urlcolor=arxivBlue,breaklinks=true]{hyperref}
\hypersetup{
  pdftitle={Triptych: Benchmarking LLM Agents on RTL Bugs with Linked Root Causes, Assertions, and Stimuli},
  pdfauthor={Yinshuai Li, Jinyan Xu, Liangwei Qiu, Wei Peng, Yinqian Zhang},
  pdfkeywords={RTL verification, LLM agents, hardware bug benchmark, fault localization, assertion generation, stimulus generation}
}
\fancypagestyle{plain}{%
  \fancyhf{}%
  \fancyfoot[C]{\footnotesize\color{black!65}\thepage}%
}
\makeatletter
\let\ps@IEEEtitlepagestyle\ps@plain
\makeatother

\newcommand{\sysname}{\textsc{Triptych}\xspace}

\newcommand{\bheading}[1]{{\vspace{2pt}\noindent{\textbf{#1}}}}

\newcommand{\secref}[1]{\mbox{Sec.~\ref{#1}}\xspace}
\newcommand{\figref}[1]{\mbox{Fig.~\ref{#1}}}
\newcommand{\tabref}[1]{\mbox{Tab.~\ref{#1}}}

\newtcolorbox{notebox}{enhanced, colback=black!5, colframe=black!60, boxrule=0.4pt, arc=1.5pt,
  left=3pt, right=3pt, top=1.5pt, bottom=1.5pt, boxsep=0pt, before skip=3pt, after skip=3pt}
\newcommand{\keyidea}[1]{\begin{notebox}\textbf{Key idea.} \emph{#1}\end{notebox}}
\newcounter{takeaway}
\newcommand{\takeaway}[1]{\refstepcounter{takeaway}\begin{notebox}\textbf{Takeaway \thetakeaway.} \emph{#1}\end{notebox}}

\title{\sysname: Benchmarking LLM Agents on RTL Bugs with Linked Root Causes, Assertions, and Stimuli}

\author{%
  \IEEEauthorblockN{%
    Yinshuai Li\IEEEauthorrefmark{1},
    Jinyan Xu\IEEEauthorrefmark{2},
    Liangwei Qiu\IEEEauthorrefmark{1},
    Wei Peng\IEEEauthorrefmark{1},
    Yinqian Zhang\IEEEauthorrefmark{1}%
  }%
  \IEEEauthorblockA{%
    \IEEEauthorrefmark{1}Southern University of Science and Technology \qquad
    \IEEEauthorrefmark{2}National University of Singapore%
  }%
}

\begin{document}

\maketitle

\begin{abstract}
Deploying LLM agents for RTL debugging and verification requires diagnosing which reasoning steps succeed and which fail.
However, existing benchmarks typically evaluate a single end-to-end outcome per bug, such as patch pass rate, obscuring whether failures stem from fault localization, invariant specification, or test generation.
We introduce \sysname, a repository-level benchmark that annotates each of 130 RTL bugs with three linked references, namely its root-cause statements, a violation-detecting assertion, and positive/negative stimuli.
The three references validate one another in co-simulation, and each of them scores a separate task on the bug.
In these tasks, the agent must localize the bug, write an assertion that detects it, and generate a stimulus that triggers it.
In addition, design-comprehension probes on the six processor and SoC designs that contain the bugs show how well agents comprehend the RTL.
In total, \sysname comprises 1,300 task instances over 122,888 lines of RTL.
Seven LLM agents with repository-navigation tools localize the buggy module with 83.0\% F1 on average but the buggy statements with 54.0\%.
They reach 61.4\% on assertion generation and 46.5\% on stimulus generation.
Per-bug scores of the three tasks correlate weakly, with mean Spearman coefficients between 0.11 and 0.21.
Therefore, for each bug, the score of one task is a weak proxy for the others, and \sysname reports all three.
\end{abstract}

\section{Introduction}
\label{sec:intro}

Large language models (LLMs) now take on parts of the debugging and verification of register-transfer level (RTL) designs.
For example, LLM-based tools repair buggy RTL~\cite{tsai2024rtlfixer, xu2024meic} and generate stimuli and assertions for verification~\cite{zhang2025llm4dv, maddala2024laag, tashdid2026atlas}.
LLM agents go further because they work through whole design repositories with file-browsing and search tools~\cite{cui2026hwe}.
Before engineers rely on such agents, they need to diagnose which stages of bug analysis agents handle reliably and where they break down.

\begin{figure*}[t]
    \centering
    \includegraphics[width=\textwidth]{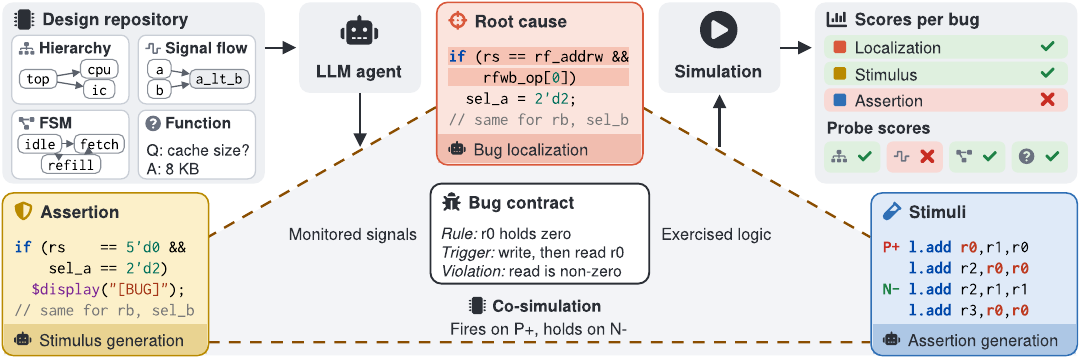}
    \caption{Workflow of \sysname, with an or1200 bug as the example. P+ and N- are positive and negative stimuli. Each corner holds one reference and the agent task that it scores, and the dashed sides are the cross-validation relations. For example, we simulate the stimulus of the agent with the reference assertion, and its assertion with the reference stimuli.}
    \label{fig:overview}
\end{figure*}

However, existing RTL benchmarks score one outcome per bug.
For example, repair benchmarks check whether the repaired design passes its simulation tests~\cite{cui2026hwe}, whereas assertion benchmarks check the assertions that the model generates~\cite{pulavarthi2025assertionbench, nie2026hiersva}.
\textbf{One outcome hides the step at which the agent failed}, which may be localizing the buggy logic, asserting the behavior that the bug violates, or generating a stimulus that triggers it.
For instance, the authors of HWE-Bench examined a sample of agent trajectories and patches to explain the failed repairs.
They trace the majority of these failures to fault localization, hardware-semantic reasoning and cross-artifact coordination~\cite{cui2026hwe}.
The benchmark itself cannot score these steps because its references for each bug are a patch and a test.

We introduce \sysname, a repository-level benchmark that scores LLM agents on three linked tasks for each RTL bug.
Building it raises three challenges.

\bheading{Challenge 1. Scoring the steps separately requires one reference per step.}
We therefore annotate each bug with three references.
The root-cause statements localize the buggy logic, an assertion \emph{fires} when the design violates the expected behavior, and stimuli are assembly programs that trigger the bug.
For example, \figref{fig:overview} shows these three references for an or1200 bug, in which forwarding hands a value written to register r0 to the next instruction, although r0 should always hold zero.
Each reference then gives rise to one task.
The agent must \emph{localize} the root cause, write an \emph{assertion} that detects the violation, and generate a \emph{stimulus} that triggers the bug.
We score its assertion by simulating it with the reference stimuli, and its stimulus by simulating it with the reference assertion.
Because the three tasks start from one bug description, we can compare performance across all three stages on the exact same defect.

\bheading{Challenge 2. Hand-written references depend on judgment.}
For example, two experts may mark different lines as the root cause, and an assertion may fire for reasons other than the bug.
We therefore cross-validate the three references in co-simulation, where each stimulus runs on the design under test with the assertion embedded in its RTL.
All stimuli that trigger the bug (\emph{positive} stimuli) must fire the assertion, whereas the assertion must hold on all stimuli that exercise neighboring behavior (\emph{negative} stimuli).
The signals that the assertion monitors then tie the root-cause statements to the violation that we observe in simulation.

\bheading{Challenge 3. Failed bug tasks may come from misunderstanding the design.}
We therefore add design-comprehension probes, which score how well agents comprehend the designs separately from their bug analysis.
The probes ask for the design hierarchy, the fan-in and fan-out cones of signals, the finite-state machines (FSMs) and the functional behavior of the designs that contain the bugs.
Their references come from static analysis and from specifications.

\sysname covers six open-source processor and system-on-chip (SoC) designs with 122,888 lines of RTL in 616 modules.
Its 130 bugs of 45 Common Weakness Enumeration (CWE) types give 390 linked task instances, and its probes add 910 instances.
We evaluate seven LLM agents that navigate the design repositories with file-browsing and search tools.
On the probes, the agents extract FSMs with 95.1\% F1 on average and answer functional questions with 90.9\%, but they reach 44.0\% on the edges of fan-out cones.
On the bugs, they localize the buggy module with 83.0\% F1 but the buggy statements with 54.0\%.
They reach 61.4\% on assertion generation and 46.5\% on stimulus generation.
The per-bug scores of the three tasks correlate weakly, with mean Spearman coefficients between 0.11 and 0.21.
For three of the models and a subset of the bugs, we also hand one reference to the agent as input.
The reference assertion then raises stimulus generation by 14.6 to 25.0 points, whereas the reference root cause raises it by 0.0 to 9.8 points.

In summary, we make the following contributions.
\begin{itemize}
    \item \textbf{Linked bug annotation.}
    We annotate 130 RTL bugs with three references that validate one another in co-simulation, namely root-cause statements, an assertion and stimuli.

    \item \textbf{Multi-stage bug tasks and comprehension probes.}
Across six processor and SoC repositories (122,888 lines of RTL), we construct 1,300 automatically scored instances: 390 linked bug-analysis tasks and 910 static/specification-grounded comprehension probes.

    \item \textbf{Evaluation of seven agents.}
    We report how the agents fail at each step and show that the per-bug score of one step is a weak proxy for the others.
\end{itemize}

\section{Related Work}
\label{sec:related_work}

\bheading{Generation benchmarks.}
Several RTL benchmarks for LLMs target specification-to-RTL generation~\cite{lu2024rtllm,liu2023verilogeval,liu2024openllm,purini2025archxbench}.
They score the generated design, whereas \sysname scores the analysis of existing RTL.

\bheading{Comprehension benchmarks.}
DeepCircuitX~\cite{li2025deepcircuitx} and DeepRTL~\cite{liu2025deeprtl} assess functional descriptions of modules, whereas RTL-Repo~\cite{allam2024Rtlrepo} and RTL-BenchLS~\cite{wang2026rtlbenchls} measure comprehension indirectly through code completion and reconstruction.
Our probes add structure tasks whose references come from static analysis of whole designs.

\bheading{Bug and verification benchmarks.}
\tabref{tab:related} compares benchmarks with bug-related tasks.
RTL-BenchLS and HWE-Bench~\cite{cui2026hwe} score end-to-end issue repair in repositories, with HWE-Bench also reporting file-level patch precision.
AssertionBench~\cite{pulavarthi2025assertionbench} and HierSVA~\cite{nie2026hiersva} evaluate generated assertions with formal tools, and HierSVA additionally tests them on 28 buggy modules.
FIXME~\cite{wan2026fixme} and CVDP~\cite{pinckney2025cvdp} cover repair, assertion generation and coverage-oriented stimulus generation, but both restrict inputs to module-scale or pre-filtered oracle contexts and evaluate each category on separate, unlinked problems.
\sysname complements these suites by operating on full design repositories and scoring localization, assertion generation and bug-triggering stimulus synthesis on the exact same bug, enabling the per-bug analyses in \secref{sec:eval}.

\begin{table}[t]
    \centering
    \small
    \caption{Bug-related tasks in RTL benchmarks for LLMs, with bug localization (Loc.), assertion (Assert.) and stimulus (Stim.) generation. Tasks are scored directly ($\bullet$), or indirectly or without a target bug ($\circ$). Linked tasks share bugs.}
    \label{tab:related}
    \setlength{\tabcolsep}{3.4pt}
    \begin{tabular}{@{}lcccccc@{}}
        \toprule
        Benchmark & Scope & Repair & Loc. & Assert. & Stim. & Linked \\
        \midrule
        RTL-BenchLS    & Repo.  & $\bullet$ &           &           &           &  \\
        HWE-Bench      & Repo.  & $\bullet$ & $\circ$   &           &           &  \\
        AssertionBench & Module &           &           & $\bullet$ &           &  \\
        HierSVA        & Module &           &           & $\bullet$ &           &  \\
        FIXME          & Module & $\bullet$ &           & $\bullet$ & $\circ$   &  \\
        CVDP           & Module & $\bullet$ &           & $\bullet$ & $\circ$   &  \\
        \midrule
        \sysname       & Repo.  &           & $\bullet$ & $\bullet$ & $\bullet$ & $\bullet$ \\
        \bottomrule
    \end{tabular}
\end{table}

\bheading{Bug resources and single-step tools.}
HardFails and Hack@DAC describe software-exploitable hardware bugs in text~\cite{dessouky2019hardfails,hackatdac21}.
Rogers et al.\ write SystemVerilog assertions for known bugs in or1200 and three Hack@DAC designs~\cite{rogers2024security}, and Kande et al.\ compare the security assertions that LLMs generate with reference assertions~\cite{kande2024security}.
Other work automates one step of bug analysis.
SecureRAG-RTL~\cite{hasan2026securerag} and Location is Key~\cite{lociskey} localize vulnerable or buggy RTL, ATLAS~\cite{tashdid2026atlas} translates threat models into assertions, and RTL fuzzers~\cite{difuzzrtl,morfuzz,dejavuzz} generate stimuli.
Each of these works covers one step or one kind of reference, whereas \sysname links the root cause, an assertion and stimuli of each bug and validates them against one another.

\section{Linked Bug Annotation}
\label{sec:annotation}

\figref{fig:overview} shows the workflow of \sysname.
This section presents the bugs, their three linked references and the three tasks, which form the triangle of the figure.
\secref{sec:probes} presents the probes.

\subsection{Designs and Bugs}
\sysname builds on six open-source RTL designs written in Verilog and SystemVerilog.
Four of them are processor cores, namely or1200~\cite{or1200}, mor1kx~\cite{mor1kx} and or1k\_marocchino~\cite{or1k_marocchino} for the OpenRISC instruction set and CVA6~\cite{cva6} for RISC-V.
The other two are the SoC designs PULPissimo~\cite{pulpissimo} and OpenPiton~\cite{balkind2016openpiton}.
The cores cover two instruction sets and different microarchitectures, and the SoCs extend the corpus to system-level logic such as interconnects and peripherals.
Because RTL behavior varies with the configuration, we fix the configuration of each design and use it for both the RTL that the agent reads and the references.

We select bugs that software can trigger because assembly programs can then serve as their stimuli.
The resulting corpus contains 130 bugs, and all bugs of each design coexist in its RTL.
The three OpenRISC cores contribute 35 real bugs, which are either still present or historical bugs that we reintroduce from their patches.
The other three designs contribute 95 bugs, primarily vulnerabilities inserted and documented by the Hack@DAC organizers with short descriptions and CWE labels~\cite{dessouky2019hardfails,hackatdac21}.
Across all 130 bugs, three were previously undocumented.
We found them when we compared the designs with their specifications and when we inspected agent outputs.
\tabref{tab:corpus} lists the bugs and probe instances per design.

\begin{table}[t]
    \centering
    \small
    \caption{Designs with their probe instances and bugs. Bugs may carry several CWE types, and the total counts each type once.}
    \label{tab:corpus}
    \setlength{\tabcolsep}{2.4pt}
    \begin{tabular}{@{}lrrrrrrrr@{}}
        \toprule
        Design & Lines & Mod. & Hier. & Trace & FSM & QA & Bugs & CWE \\
        \midrule
        or1200            & 18,437 & 104 & 30 & 80 & 21 & 31 & 15 &  5 \\
        mor1kx            & 18,274 &  47 & 24 & 80 & 27 & 19 & 15 &  8 \\
        or1k\_marocchino & 13,577 &  37 & 24 & 80 & 18 & 16 &  5 &  6 \\
        CVA6              & 35,037 & 253 & 32 & 80 & 33 & 18 & 28 & 18 \\
        PULPissimo        & 15,733 &  80 & 27 & 80 & 24 & 20 & 12 & 11 \\
        OpenPiton         & 21,830 &  95 & 27 & 80 & 21 & 18 & 55 & 24 \\
        \midrule
        Total             & 122,888 & 616 & 164 & 480 & 144 & 122 & 130 & 45 \\
        \bottomrule
    \end{tabular}
\end{table}

\subsection{Three References per Bug}
\label{sec:references}
Bug analysis involves three steps, namely localizing the buggy logic, asserting the violated behavior and generating a stimulus that triggers the bug.
Scoring each step requires its reference, and comparing the steps bug by bug requires all three references per bug.
\keyidea{We annotate each bug with three references and derive one task from each.}
We first manually distill each bug into a \emph{bug contract} from its issue tracker and dataset documentation.
The contract states the rule that the design must respect, the condition that triggers the bug and the behavior that violates the rule.
It describes them in terms of behavior and hides the modules and signals of the bug because the agent later receives the contract as the bug description and must localize the bug itself.
Guided by the contract, experts then write the three references.
\begin{itemize}
    \item \textbf{Root cause.} It comprises the RTL statements that cause the violation and the modules that contain them.
    \item \textbf{Assertion.} It checks internal signals and fires when the violation occurs in simulation.
    \item \textbf{Stimuli.} They are assembly programs of two kinds. \emph{Positive} stimuli trigger the bug, whereas \emph{negative} stimuli exercise related behavior on which the assertion must hold.
\end{itemize}
For example, in the or1200 bug of \figref{fig:overview}, the root cause is the pair of forwarding conditions that lack a comparison of the destination register with r0.
The assertion fires when forwarding supplies an operand that reads r0.
The positive stimulus writes r0 and reads it in the next instruction, whereas the negative stimulus writes r2 before it reads r0.

\subsection{Cross-Validation in Co-Simulation}
\label{sec:crossval}
Hand-written references depend on the judgment of their authors.
However, the three references of each bug describe one violation, and disagreements between them in simulation therefore expose errors.
\keyidea{We make the three references of each bug validate one another in co-simulation.}
We build the references of each bug iteratively.
First, experts mark candidate root-cause statements and write the assertion so that it monitors the microarchitectural conditions of the violation.
Second, they write positive stimuli that cover the instruction types and conditions that trigger the bug, and negative stimuli that exercise this logic without triggering the bug.
Third, we run all stimuli in co-simulation, in which the RTL simulation of the design under test (DUT) and an instruction set simulator (ISS) execute each stimulus side by side~\cite{difuzzrtl,morfuzz}, with the assertion embedded in the RTL.
We accept positive stimuli when the bug manifests as a mismatch between the DUT and the ISS or as an anomaly in the monitored outputs.
We repeat these steps until all positive stimuli fire the assertion and the assertion holds on all negative stimuli.
The negative stimuli guard against assertions that fire too broadly.
For example, an assertion that fired on all reads of r0 would fail on the negative stimulus of \figref{fig:overview}, which reads r0 after writing r2.
Finally, experts trace the signals that the assertion monitors backward through the RTL and refine the boundaries of the root-cause statements, which then correspond to the violation that we observe in simulation.

\subsection{Tasks and Scoring}
\label{sec:tasks}
All three tasks take the configured RTL codebase and the bug contract as input.
This identical input enables direct per-bug comparison across tasks.
Correct assertions and stimuli may differ textually from the references.
We therefore score both in simulation.
Specifically, we simulate the assertion of the agent with the reference stimuli and its stimulus with the reference assertion.

\bheading{Bug localization.}
The agent names the buggy modules with their files and the RTL statements that cause the violation.
We score its answer at two levels because agents may find the buggy module but miss the buggy statements.
At module level, we compare the \texttt{(file, module)} pairs of the answer with those of the reference root cause, and at statement level, the \texttt{(file, line)} pairs.
At both levels, we count exact matches.
Each scored statement occupies one line of the RTL, which lets line numbers identify statements.

\bheading{Assertion generation.}
The agent outputs an assertion and the RTL location at which to insert it.
Here, an \emph{assertion} is a non-blocking monitor (e.g., procedural \texttt{\$display}) rather than halting SVA, preventing premature aborts before triggering the bug.
We insert the assertion and simulate all positive and negative stimuli of the bug.
The positive stimuli show whether the assertion detects the bug, whereas the negative stimuli show whether it holds on related behavior.
Accordingly, positive stimuli on which it fires count as true positives, negative stimuli on which it fires as false positives, and positive stimuli on which it holds as false negatives.

\bheading{Stimulus generation.}
The agent writes one stimulus, which is an assembly program.
The contract names the trigger condition in words, and the agent must write a program that reaches this condition on the design.
We simulate the stimulus with the reference assertions of all bugs of the design, which separates stimuli that trigger no bug from stimuli that trigger other bugs.
The stimulus is a true positive when the assertion of the target bug fires, whether or not other assertions fire as well.
Otherwise, it is a false negative, and it is also a false positive when the assertion of any other bug fires.
Therefore, the F1 of each stimulus is either 1 or 0, and the macro-averaged F1 of this task is the share of bugs that the agent triggers.

For the three tasks, we compute precision, recall and F1, and we report F1 unless stated otherwise.
Outputs that are malformed, fail to compile or assemble, time out or fail at runtime score zero, as do metrics with a zero denominator.

\section{Design-Comprehension Probes}
\label{sec:probes}

When agents fail bug tasks, they may have misunderstood the design before analyzing the bug.
To separate design comprehension from bug analysis, we evaluate comprehension directly using references derived from RTL static analysis and design specifications.
\keyidea{We add design-comprehension probes on the buggy designs, with references from static analysis and specifications.}
Shown in the repository block of \figref{fig:overview}, the four probes target module hierarchy, signal connectivity, control FSMs and functional behavior.
Every probe provides the configured RTL codebase as context alongside a probe-specific query.

\subsection{Structure Probes}
\label{sec:rtlref}
Three probes test whether the agent recovers static RTL structure, providing exact references free of human judgment.

\bheading{Design hierarchy.}
This probe targets structural composition.
Given a top module, the agent outputs the hierarchy below it as a rooted instance tree.
Its scoring units are two separately evaluated sets: instance \emph{nodes} as \texttt{(path, module)} pairs, giving each instance's full hierarchical path and module type, and instantiation \emph{edges} as direct \texttt{(parent, child)} instance pairs.

\bheading{Signal-flow tracing.}
This probe targets one-cycle signal connectivity.
Given a query signal's full hierarchical path and a tracing direction, the agent outputs a rooted signal tree that crosses module boundaries only through port connections and terminates at registers.
Backward tracing recursively collects all drivers to form the fan-in cone, whereas forward tracing recursively collects all loads to form the fan-out cone.
Its scoring units are two separately evaluated sets: signal \emph{nodes}, identified by the full hierarchical paths of wires, registers and ports, and directed \texttt{(driver, load)} dependency \emph{edges}.

\bheading{FSM extraction.}
This probe targets stateful control logic.
Given a module containing an FSM, the agent outputs the state register and a transition table of all valid state transitions.
Its scoring units are directed \texttt{(source, destination)} state pairs associated with that state register.

\bheading{References.}
We compute all structure references on the exact RTL configuration that the agent reads.
For hierarchies and signal cones, Surelog~\cite{dargelas2020universal} parses and elaborates the design, from which we extract the instance tree and one-cycle driver-load dependencies, preserving intermediate port nodes across module boundaries.
For FSMs, a Yosys~\cite{wolf2013yosys} pass identifies the state registers and extracts their transition tables.

\begin{figure*}[t]
    \centering
    \definecolor{scHi}{RGB}{57,135,229}
\newcommand{\sccell}[5]{%
  \pgfmathsetmacro{\scmix}{#4}%
  \fill[scHi!\scmix!white] (#1,#2) rectangle ++(#3,-0.40);
  \draw[white, line width=0.6pt] (#1,#2) rectangle ++(#3,-0.40);
  \node[font=\small] at ({#1+#3/2},{#2-0.20}) {#5};}
\begin{tikzpicture}[x=1cm,y=1cm, every node/.style={font=\small, text=black, inner sep=0pt}]
  \def\scw{1.262}
  \def\scx{2.45}
  \def\scg{0.20}
  \foreach \i/\a in {0.5/FSM,7.5/QA}{
    \node[anchor=base] at ({\scx+\i*\scw},0.34) {\a};}
  \foreach \i/\a in {2/Hierarchy,4/Backward trace,6/Forward trace}{
    \node[anchor=base] at ({\scx+\i*\scw},0.52) {\a};
    \node[anchor=base] at ({\scx+(\i-0.5)*\scw},0.17) {nodes};
    \node[anchor=base] at ({\scx+(\i+0.5)*\scw},0.17) {edges};}
  \node[anchor=base] at ({\scx+\scg+9*\scw},0.52) {Localization};
  \node[anchor=base] at ({\scx+\scg+8.5*\scw},0.17) {module};
  \node[anchor=base] at ({\scx+\scg+9.5*\scw},0.17) {statement};
  \node[anchor=base] at ({\scx+\scg+10.5*\scw},0.34) {Assertion};
  \node[anchor=base] at ({\scx+\scg+11.5*\scw},0.34) {Stimulus};
  \draw[line width=0.5pt] (\scx,0.92) -- ({\scx+8*\scw},0.92);
  \draw[line width=0.5pt] ({\scx+\scg+8*\scw},0.92) -- ({\scx+\scg+12*\scw},0.92);
  \node[anchor=base] at ({\scx+4*\scw},1.04) {Design-comprehension probes};
  \node[anchor=base] at ({\scx+\scg+10*\scw},1.04) {Bug tasks};
  \foreach \r/\name/\va/\vb/\vc/\vd/\ve/\vf/\vg/\vh/\vi/\vj/\vk/\vl in {
    0/DeepSeek-V4/96.13/81.52/81.31/77.59/75.33/58.31/54.12/90.66/89.78/61.71/66.18/62.31,
    1/GLM-5.1/96.01/83.53/83.33/74.78/70.66/73.01/72.37/94.76/84.22/57.31/80.35/62.31,
    2/Kimi-K2.5/95.04/65.79/65.51/53.85/38.30/41.46/37.58/93.33/84.89/54.35/54.90/49.23,
    3/Qwen-122B/89.77/64.40/63.66/42.28/37.46/32.03/28.48/88.84/84.89/48.92/47.16/9.23,
    4/Qwen-397B/95.99/70.02/69.63/60.72/58.02/38.85/34.89/92.63/80.89/55.58/60.01/29.23,
    5/Gemini 3/96.85/69.23/68.99/40.47/36.24/33.89/31.83/86.77/77.96/49.50/65.10/60.00,
    6/GPT-5.4-mini/96.00/72.67/72.36/69.47/65.90/55.69/49.03/89.57/78.22/50.34/56.00/53.08}{
    \node[anchor=east] at ({\scx-0.12},{-0.40*\r-0.20}) {\name};
    \foreach \i/\v in {0/\va,1/\vb,2/\vc,3/\vd,4/\ve,5/\vf,6/\vg,7/\vh}{
      \sccell{\scx+\i*\scw}{-0.40*\r}{\scw}{\v}{\v}}
    \foreach \i/\v in {8/\vi,9/\vj,10/\vk,11/\vl}{
      \sccell{\scx+\scg+\i*\scw}{-0.40*\r}{\scw}{\v}{\v}}}
  \node[anchor=east] at ({\scx-0.12},{-0.40*7-0.08-0.20}) {\emph{Average}};
  \foreach \i/\v in {0/95.1,1/72.5,2/72.1,3/59.9,4/54.6,5/47.6,6/44.0,7/90.9}{
    \sccell{\scx+\i*\scw}{-0.40*7-0.08}{\scw}{\v}{\emph{\v}}}
  \foreach \i/\v in {8/83.0,9/54.0,10/61.4,11/46.5}{
    \sccell{\scx+\scg+\i*\scw}{-0.40*7-0.08}{\scw}{\v}{\emph{\v}}}
  \node[anchor=east] at ({\scx-0.12},{-0.40*8-0.10-0.17}) {Instances};
  \foreach \i/\v in {0/144,1/164,2/164,3/240,4/240,5/240,6/240,7/122}{
    \node at ({\scx+(\i+0.5)*\scw},{-0.40*8-0.10-0.17}) {\v};}
  \foreach \i/\v in {8/130,9/130,10/130,11/130}{
    \node at ({\scx+\scg+(\i+0.5)*\scw},{-0.40*8-0.10-0.17}) {\v};}
\end{tikzpicture}
    \caption{Macro-averaged F1 (\%) of each model on each task, with the average over the seven models and the number of instances per task.}
    \label{fig:overall_performance}
\end{figure*}

\subsection{Functional QA}
\label{sec:funcqa}
The fourth probe targets design functionality.
Given a top module and a natural-language question about the implemented logic, such as the size of the data cache, the agent outputs a concise answer grounded in RTL modules and signals.
We build and verify the questions using the design specification, which remains hidden from the agent so that answers must be derived from the RTL.

\bheading{Questions and answers.}
To cover diverse behaviors of each design, we organize functions by topic, such as address translation for processors and interrupt routing for SoCs.
For each topic, Claude Opus 4.7 extracts facts from the specification and drafts questions with reference answers; we exclude this model from our evaluation because it both drafts questions and judges answers.
Because specifications often describe configurable design families, we restrict extracted facts to the RTL configuration that the agent reads and discard candidates with ambiguous answers.
We then manually verify each pair against the specification and correct mismatches.

\bheading{Judging.}
To score factual content independently of wording, we decompose each reference answer into \emph{semantic atoms}, which serve as the scoring units; each atom captures one behavioral fact with normalized values and conditions.
Claude Opus 4.7 acts as the judge on anonymized agent responses.
Comparing the response against the reference atoms, it labels each response claim as matched or unsupported, and each unaddressed reference atom as omitted.
To validate the judge, we manually reviewed 210 randomly sampled atom-level decisions, 30 per evaluated model, and observed 97\% agreement with our assessment.

\subsection{Scoring}
Across all four probes, we score each instance by matching response units one-to-one against reference units.
For the structure probes, units match by exact identity after normalizing hierarchical paths and state encodings, with nodes and edges scored separately for hierarchy and signal-flow tracing.
For functional QA, claims match reference semantic atoms by semantic entailment via the judge.
Matched units count as true positives, extra predicted units or unsupported claims as false positives, and missed reference units or omitted atoms as false negatives.
From these counts, we compute per-instance precision, recall and F1, assigning zero to missing or malformed outputs and metrics with a zero denominator.

\section{Evaluation}
\label{sec:eval}

We evaluate LLM agents on both parts of \sysname: design-comprehension probes assess how well agents recover RTL structure and function, while the three linked bug tasks diagnose where bug analysis breaks down.
Because the bug tasks share identical bug contracts and mutually validated references, we further test per-bug consistency across tasks and measure how reference information from one step assists another.
We address four research questions:
\begin{itemize}
    \item \textbf{RQ1.} How well do agents comprehend the structure and function of RTL designs?
    \item \textbf{RQ2.} How well do agents localize each bug, assert its violation and generate a stimulus that triggers it?
    \item \textbf{RQ3.} Does success on one bug task predict success on the others for the same bug?
    \item \textbf{RQ4.} How much do the reference root cause and reference assertion improve assertion and stimulus generation?
\end{itemize}

\subsection{Experimental Setup}
\label{sec:setup}

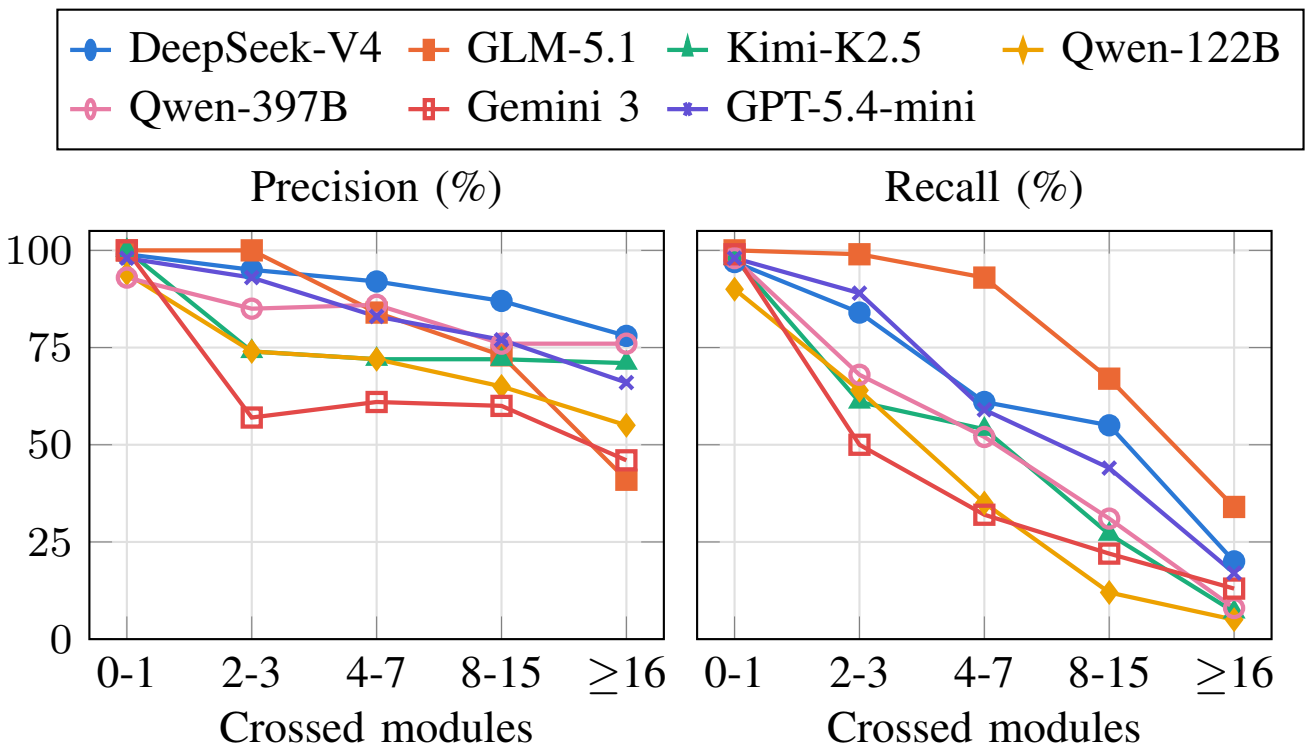
\begin{figure}[t]
    \centering
    \definecolor{mdA}{HTML}{2A78D6}
\definecolor{mdB}{HTML}{EB6834}
\definecolor{mdC}{HTML}{1BAF7A}
\definecolor{mdD}{HTML}{EDA100}
\definecolor{mdE}{HTML}{E87BA4}
\definecolor{mdF}{HTML}{E34948}
\definecolor{mdG}{HTML}{6250D6}
\pgfplotsset{
  trA/.style={mdA, mark=*, mark options={fill=mdA}},
  trB/.style={mdB, mark=square*, mark options={fill=mdB}},
  trC/.style={mdC, mark=triangle*, mark options={fill=mdC}},
  trD/.style={mdD, mark=diamond*, mark options={fill=mdD}},
  trE/.style={mdE, mark=o},
  trF/.style={mdF, mark=square},
  trG/.style={mdG, mark=x},
}
\begin{tikzpicture}
\begin{groupplot}[
  group style={group size=2 by 1, horizontal sep=0.22cm, y descriptions at=edge left},
  width=3.8cm, height=2.7cm, scale only axis,
  ymin=0, ymax=105, ytick={0,25,50,75,100},
  xmin=0.7, xmax=5.3, xtick={1,2,3,4,5}, xticklabels={0-1,2-3,4-7,8-15,$\geq$16},
  tick label style={font=\small}, label style={font=\small}, title style={font=\small, yshift=-5pt},
  xlabel={Crossed modules}, xlabel style={yshift=3pt},
  grid=major, grid style={black!12},
  every axis plot/.append style={line width=0.8pt, mark size=1.7pt},
  legend style={font=\small, draw=black, line width=0.4pt, legend columns=4, column sep=1pt,
                /tikz/every even column/.append style={column sep=2.5pt}, inner sep=2pt},
  legend image post style={xscale=0.45},
  legend cell align=left,
]
\nextgroupplot[title={Precision (\%)}, legend to name=tracelegend]
  \addplot[trA] coordinates {(1,99) (2,95) (3,92) (4,87) (5,78)};  \addlegendentry{DeepSeek-V4}
  \addplot[trB] coordinates {(1,100) (2,100) (3,84) (4,73) (5,41)}; \addlegendentry{GLM-5.1}
  \addplot[trC] coordinates {(1,100) (2,74) (3,72) (4,72) (5,71)};  \addlegendentry{Kimi-K2.5}
  \addplot[trD] coordinates {(1,94) (2,74) (3,72) (4,65) (5,55)};   \addlegendentry{Qwen-122B}
  \addplot[trE] coordinates {(1,93) (2,85) (3,86) (4,76) (5,76)};   \addlegendentry{Qwen-397B}
  \addplot[trF] coordinates {(1,100) (2,57) (3,61) (4,60) (5,46)};  \addlegendentry{Gemini 3}
  \addplot[trG] coordinates {(1,98) (2,93) (3,83) (4,77) (5,66)};   \addlegendentry{GPT-5.4-mini}
\nextgroupplot[title={Recall (\%)}]
  \addplot[trA] coordinates {(1,97) (2,84) (3,61) (4,55) (5,20)};
  \addplot[trB] coordinates {(1,100) (2,99) (3,93) (4,67) (5,34)};
  \addplot[trC] coordinates {(1,98) (2,61) (3,54) (4,27) (5,7)};
  \addplot[trD] coordinates {(1,90) (2,64) (3,35) (4,12) (5,5)};
  \addplot[trE] coordinates {(1,98) (2,68) (3,52) (4,31) (5,8)};
  \addplot[trF] coordinates {(1,99) (2,50) (3,32) (4,22) (5,13)};
  \addplot[trG] coordinates {(1,98) (2,89) (3,59) (4,44) (5,17)};
\end{groupplot}
\node[anchor=south] at ($(group c1r1.north west)!0.5!(group c2r1.north east)+(0,0.42cm)$) {\pgfplotslegendfromname{tracelegend}};
\end{tikzpicture}
    \caption{Node-level precision and recall of signal-flow tracing by the number of crossed modules, over both directions.}
    \label{fig:trace}
\end{figure}

\bheading{Models.}
We evaluate seven tool-capable LLMs across six providers, ordered as in \figref{fig:overall_performance}: DeepSeek-V4-Flash (DeepSeek-V4, DeepSeek), GLM-5.1 (Zhipu AI), Kimi-K2.5 (Moonshot AI), Qwen3.5-122B-A10B (Qwen-122B, Alibaba), Qwen3.5-397B-A17B (Qwen-397B, Alibaba), Gemini 3 Flash Preview (Gemini~3, Google) and GPT-5.4-mini (OpenAI).

\bheading{Agent.}
To compare models under identical conditions, all models run within the same repository-navigation loop with identical inputs, prompts and tools.
The tool set supports directory browsing, file reading, keyword search and file writing (used to submit generated assertions and stimuli), but excludes compilers, assemblers and simulators, establishing a clean baseline before execution feedback.
All models run with reasoning (thinking) mode enabled for one pass per instance.
We impose no token cap but limit execution to 60 agent rounds or 190 tool calls, prompting the agent to finalize its answer in the last round.
About 5\% of runs hit either limit; missing or invalid answers score zero.
Across models, runs average 15.0--27.8 rounds and 0.72--1.53 million tokens.
We compute per-instance precision, recall and F1 as defined in \secref{sec:tasks} and \secref{sec:probes}, and report macro-averages per task.

\subsection{Design Comprehension (RQ1)}
\label{sec:results}

\figref{fig:overall_performance} reports macro-averaged F1 across all tasks.
Agents comprehend localized structure and module behavior reliably, reaching 89.8--96.9\% F1 (95.1\% average) on FSM extraction and 86.8--94.8\% (90.9\% average) on functional QA.
Performance drops substantially once analysis crosses module boundaries: hierarchy recovery spans 63.7--83.5\% across nodes and edges, whereas signal-flow tracing drops to 28.5--77.6\% across directions, nodes and edges.
Forward tracing is the hardest probe, averaging 44.0\% on edges versus 54.6\% for backward tracing.
This gap between hierarchy and signal-flow tracing reflects relational density: hierarchy recovery tracks module instantiations alone, whereas signal tracing must chain continuous/procedural assignments, control conditions and port bindings across files.

\bheading{Tracing distance.}
\label{eval:trace}
To isolate the effect of spatial scale, we partition the 240 traces of each direction into five buckets of 48 instances by the number of crossed modules.
As shown in \figref{fig:trace}, all models achieve at least 90\% node recall on local traces ($\le 1$ crossed module), but diverge sharply as scope expands: GLM-5.1 retains 84\%/93\% precision/recall across 4--7 modules, whereas Gemini~3 drops to 57\%/50\% at just 2--3 modules.
Across 16 or more modules, failure shifts to conservative under-approximation: node recall plummets to 5--34\% while precision remains at 41--78\%, with recall falling below precision for every model.
Edges follow the same pattern at $\ge 16$ modules (3--35\% recall versus 39--76\% precision), showing that agents identify sparse, high-confidence signals while omitting most of the cross-module cone.

\takeaway{Agents comprehend local RTL structure well, but conservatively omit most of a signal cone as it crosses more modules.}

\subsection{Three Tasks per Bug (RQ2)}
\label{sec:rq2}

The four right columns of \figref{fig:overall_performance} report the linked bug tasks.
Agents localize the defective module reliably at 78.0--89.8\% F1 (83.0\% average), but drop to 48.9--61.7\% (54.0\% average) on exact root-cause statements.
Assertion generation spans 47.2--80.4\% (61.4\% average), exceeding statement-level localization because valid assertions can monitor observable state violations without pinpointing exact buggy lines.
Stimulus generation drops to 9.2--62.3\% (46.5\% average).
No single model dominates all steps: DeepSeek-V4 leads both localization granularities, GLM-5.1 leads assertion generation, and the two tie on stimulus generation (62.3\%).

\takeaway{Agents usually find the buggy module, but pinpointing the defective statements inside it remains a bottleneck.}

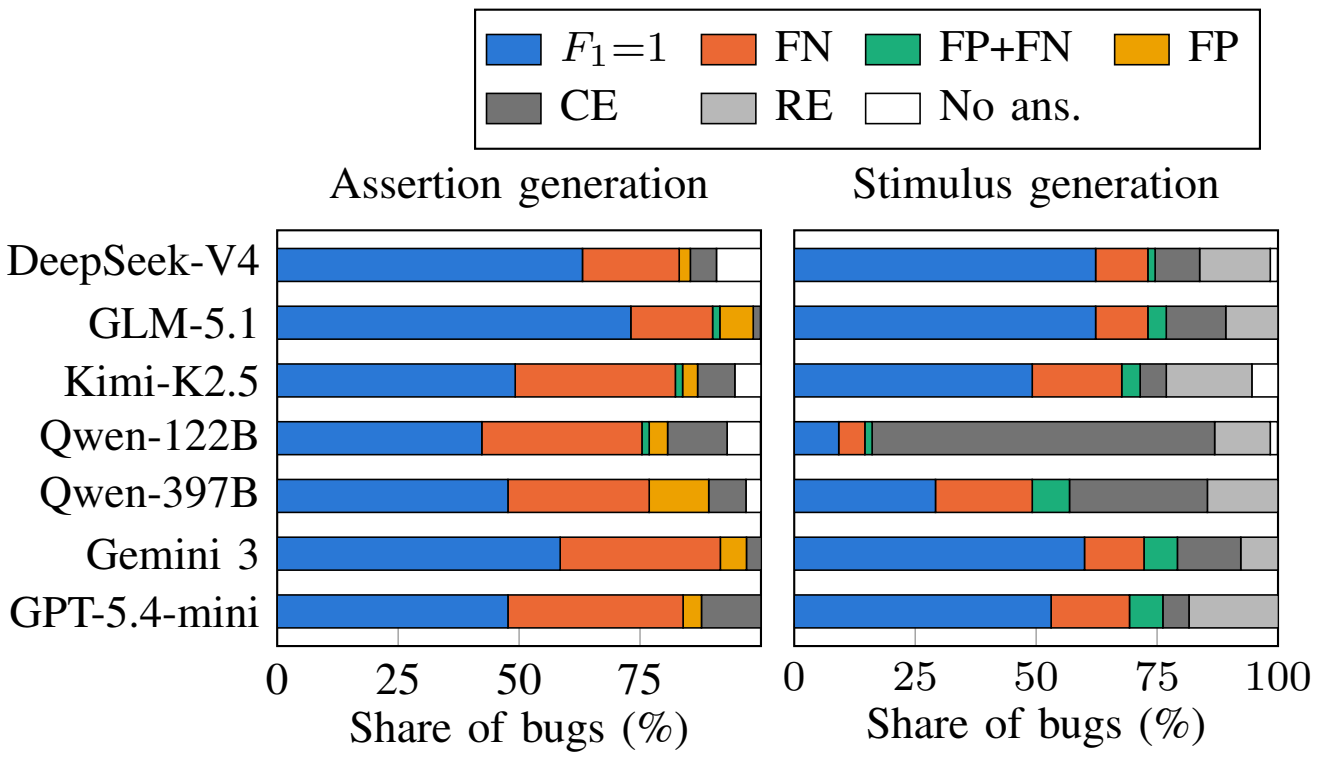
\begin{figure}[t]
    \centering
    \definecolor{ocFull}{HTML}{2A78D6}
\definecolor{ocMiss}{HTML}{EB6834}
\definecolor{ocBoth}{HTML}{1BAF7A}
\definecolor{ocFp}{HTML}{EDA100}
\begin{tikzpicture}
\begin{groupplot}[
  group style={group size=2 by 1, horizontal sep=0.22cm, y descriptions at=edge left},
  xbar stacked, /pgf/bar width=6.2pt,
  width=3.2cm, height=2.75cm, scale only axis,
  xmin=0, xmax=100, xtick={0,25,50,75,100},
  ymin=0.4, ymax=7.6, y dir=reverse,
  ytick={1,...,7}, yticklabels={DeepSeek-V4,GLM-5.1,Kimi-K2.5,Qwen-122B,Qwen-397B,Gemini 3,GPT-5.4-mini},
  ytick style={draw=none}, xtick pos=bottom,
  tick label style={font=\small}, label style={font=\small}, title style={font=\small, yshift=-5pt},
  xlabel={Share of bugs (\%)}, xlabel style={yshift=3pt},
  every axis plot/.append style={draw=black, line width=0.3pt},
  legend style={font=\small, draw=black, line width=0.4pt, legend columns=4, column sep=1.5pt,
                /tikz/every even column/.append style={column sep=4pt}, inner sep=2pt},
  legend image post style={xscale=0.6},
  legend cell align=left, area legend,
]
\nextgroupplot[title={Assertion generation}, legend to name=outcomelegend, xticklabels={0,25,50,75,}]
  \addplot[fill=ocFull] coordinates {(63.1,1) (73.1,2) (49.2,3) (42.3,4) (47.7,5) (58.5,6) (47.7,7)}; \addlegendentry{$F_1{=}1$}
  \addplot[fill=ocMiss] coordinates {(20.0,1) (16.9,2) (33.1,3) (33.1,4) (29.2,5) (33.1,6) (36.2,7)}; \addlegendentry{FN}
  \addplot[fill=ocBoth] coordinates {(0.0,1) (1.5,2) (1.5,3) (1.5,4) (0.0,5) (0.0,6) (0.0,7)};       \addlegendentry{FP+FN}
  \addplot[fill=ocFp]   coordinates {(2.3,1) (6.9,2) (3.1,3) (3.8,4) (12.3,5) (5.4,6) (3.8,7)};       \addlegendentry{FP}
  \addplot[fill=black!55] coordinates {(5.4,1) (1.5,2) (7.7,3) (12.3,4) (7.7,5) (3.1,6) (12.3,7)};    \addlegendentry{CE}
  \addplot[fill=black!28] coordinates {(0.0,1) (0.0,2) (0.0,3) (0.0,4) (0.0,5) (0.0,6) (0.0,7)};      \addlegendentry{RE}
  \addplot[fill=white]    coordinates {(9.2,1) (0.0,2) (5.4,3) (6.9,4) (3.1,5) (0.0,6) (0.0,7)};      \addlegendentry{No ans.}
\nextgroupplot[title={Stimulus generation}]
  \addplot[fill=ocFull] coordinates {(62.3,1) (62.3,2) (49.2,3) (9.2,4) (29.2,5) (60.0,6) (53.1,7)};
  \addplot[fill=ocMiss] coordinates {(10.8,1) (10.8,2) (18.5,3) (5.4,4) (20.0,5) (12.3,6) (16.2,7)};
  \addplot[fill=ocBoth] coordinates {(1.5,1) (3.8,2) (3.8,3) (1.5,4) (7.7,5) (6.9,6) (6.9,7)};
  \addplot[fill=ocFp]   coordinates {(0,1) (0,2) (0,3) (0,4) (0,5) (0,6) (0,7)};
  \addplot[fill=black!55] coordinates {(9.2,1) (12.3,2) (5.4,3) (70.8,4) (28.5,5) (13.1,6) (5.4,7)};
  \addplot[fill=black!28] coordinates {(14.6,1) (10.8,2) (17.7,3) (11.5,4) (14.6,5) (7.7,6) (18.5,7)};
  \addplot[fill=white]    coordinates {(1.5,1) (0.0,2) (5.4,3) (1.5,4) (0.0,5) (0.0,6) (0.0,7)};
\end{groupplot}
\node[anchor=south east] at ($(group c2r1.north east)+(0,0.42cm)$) {\pgfplotslegendfromname{outcomelegend}};
\end{tikzpicture}
    \caption{Outcomes of the generated assertions and stimuli over the 130 bugs. For stimuli, FN means that no assertion fires, and FP+FN that only assertions of other bugs fire.}
    \label{fig:outcomes}
\end{figure}

\bheading{Failure analysis.}
\figref{fig:outcomes} decomposes all outputs over the 130 bugs by failure mode.
Invalid outputs comprise missing or malformed answers (No ans.), compilation or assembly errors (CE) and runtime errors (RE).
Valid assertions below $F_1=1$ miss positive stimuli (FN), fire on negative stimuli (FP) or incur both errors (FP+FN).
Valid stimuli that miss the target either trigger no bug (None, counted as FN) or trigger only non-target bugs (Non-target, counted as FP+FN).

Assertions fail primarily through missed detections: FN accounts for 16.9--36.2\% of all assertions across models, compared with 2.3--12.3\% for FP.
Within FN assertions, 84.7\% never fire on any positive stimulus, while 15.3\% fire on a subset, indicating incomplete coverage of trigger conditions.

Stimuli, by contrast, fail mainly before reaching execution.
Invalid outputs average 35.5\% for stimuli versus 10.7\% for assertions, outnumbering valid missed stimuli on every model (peaking at 70.8\% assembly failures on Qwen-122B).
Among valid stimuli that miss the target, 74.4\% trigger no bug at all, while 25.6\% trigger only non-target bugs.
Restricted to valid outputs, however, stimuli trigger their target bug 69.6\% of the time on average across models, surpassing the 60.8\% share of valid assertions that achieve $F_1=1$.
Stimulus generation's lower overall F1 thus stems largely from unverified syntax and runtime errors rather than behavioral reasoning alone.

\takeaway{Agent-written assertions fail mainly by staying silent on the bug, whereas stimuli fail mainly to assemble or run.}

\subsection{Cross-Task Consistency (RQ3)}
\label{sec:rq3}

\begin{table}[!t]
    \centering\small
    \caption{Spearman correlations between the per-bug scores of two tasks, averaged over the seven models.}
    \label{tab:task_correlations}
    \setlength{\tabcolsep}{2pt}
    \begin{tabular*}{\columnwidth}{@{\extracolsep{\fill}}lccc@{}}
    \toprule
    Task pair & All mean & Valid mean & Valid range \\
    \midrule
    Localization, Assertion & $0.147$ & $0.113$ & $[-0.003,\,0.277]$ \\
    Localization, Stimulus & $0.139$ & $0.212$ & $[0.060,\,0.401]$ \\
    Assertion, Stimulus & $0.152$ & $0.200$ & $[-0.138,\,0.552]$ \\
    \bottomrule
    \end{tabular*}
\end{table}

Because all three tasks evaluate the same 130 bugs, we compute within-model Spearman correlations between per-bug F1 scores (using statement-level F1 for localization) across all 130 bugs (\emph{All}) and across bugs where both outputs are valid (\emph{Valid}, removing shared zero-score invalids).
As shown in \tabref{tab:task_correlations}, mean correlations across the seven models remain weak in both settings, spanning 0.11--0.21.
Under \emph{Valid}, localization correlates at 0.113 with assertion generation and 0.212 with stimulus generation, while assertion and stimulus generation average 0.200 (ranging from $-0.138$ to $0.552$ across models).
Across models, by contrast, task-level mean F1 scores rank the seven models consistently, with pairwise Spearman coefficients of 0.63--0.88.
Thus, while stronger models improve across the board, a model's score on one step for a given bug is a poor proxy for the remaining steps, motivating separate per-step evaluation in \sysname.

\takeaway{Success at localizing a specific bug says little about success at asserting or triggering it.}

\subsection{Effect of Reference Information (RQ4)}
\label{sec:rq4}

\begin{figure}[t]
    \centering
    \definecolor{rfGain}{HTML}{2A78D6}
\definecolor{rfGainB}{HTML}{1BAF7A}
\definecolor{rfLoss}{HTML}{EB6834}
\begin{tikzpicture}
\begin{groupplot}[
  group style={group size=1 by 2, vertical sep=1.75cm},
  xbar stacked, stack negative=separate, /pgf/bar width=5pt,
  width=4.4cm, scale only axis,
  xmin=-13, xmax=30, xtick={-10,0,10,20,30},
  y dir=reverse, ytick style={draw=none}, xtick pos=bottom,
  tick label style={font=\small}, label style={font=\small}, xlabel style={yshift=3pt},
  every axis plot/.append style={draw=black, line width=0.3pt},
  legend style={font=\small, draw=black, line width=0.4pt, legend columns=4, column sep=1.5pt,
                /tikz/every even column/.append style={column sep=4pt}, inner sep=2pt,
                at={(1.0,1.06)}, anchor=south east},
  legend image post style={xscale=0.6}, legend cell align=left, area legend,
  clip=false,
]
\nextgroupplot[height=1.2cm, ymin=0.4, ymax=3.6, ytick={1,2,3},
    yticklabels={Kimi-K2.5,DeepSeek-V4,GPT-5.4-mini}]
  \addplot[fill=rfGain]   coordinates {(14.06,1) (10.88,2) (10.05,3)}; \addlegendentry{FN $\rightarrow$ Full}
  \addplot[fill=rfGainB]  coordinates {(0.31,1) (0,2) (0.53,3)};       \addlegendentry{FP $\rightarrow$ Full}
  \addplot[fill=black!25] coordinates {(0.93,1) (2.38,2) (2.60,3)};    \addlegendentry{Other}
  \addplot[fill=rfLoss]   coordinates {(-8.82,1) (-6.99,2) (-4.55,3)}; \addlegendentry{Lost full}
  \draw[black!70, line width=0.4pt] (axis cs:0,0.4) -- (axis cs:0,3.6);
  \node[anchor=south, font=\small] at (axis cs:35,0.4) {$\Delta F_1$};
  \node[font=\small] at (axis cs:35,1) {$+6.5$};
  \node[font=\small] at (axis cs:35,2) {$+6.3$};
  \node[font=\small] at (axis cs:35,3) {$+8.6$};
\nextgroupplot[height=3.25cm, ymin=0.4, ymax=9.6, ytick={1,...,9},
    yticklabels={$+R$,$+A$,$+R{+}A$,$+R$,$+A$,$+R{+}A$,$+R$,$+A$,$+R{+}A$}]
  \addplot[fill=rfGain]  coordinates {(10.71,1) (17.86,2) (14.29,3) (9.68,4) (16.13,5) (9.68,6) (12.20,7) (14.63,8) (14.63,9)}; \addlegendentry{None $\rightarrow$ Target}
  \addplot[fill=rfGainB] coordinates {(0,1) (7.14,2) (7.14,3) (0,4) (3.23,5) (3.23,6) (0,7) (4.88,8) (4.88,9)};                \addlegendentry{Non-target $\rightarrow$ Target}
  \addplot[fill=rfLoss]  coordinates {(-10.71,1) (0,2) (0,3) (-6.45,4) (0,5) (0,6) (-2.44,7) (-4.88,8) (0,9)};                 \addlegendentry{Target lost}
  \draw[black!70, line width=0.4pt] (axis cs:0,0.4) -- (axis cs:0,9.6);
  \draw[black!45, line width=0.3pt, dashed] (axis cs:-13,3.5) -- (axis cs:30,3.5);
  \draw[black!45, line width=0.3pt, dashed] (axis cs:-13,6.5) -- (axis cs:30,6.5);
  \node[anchor=south, font=\small] at (axis cs:35,0.4) {$\Delta F_1$};
  \node[font=\small] at (axis cs:35,1) {$0.0$};
  \node[font=\small] at (axis cs:35,2) {$+25.0$};
  \node[font=\small] at (axis cs:35,3) {$+21.4$};
  \node[font=\small] at (axis cs:35,4) {$+3.2$};
  \node[font=\small] at (axis cs:35,5) {$+19.4$};
  \node[font=\small] at (axis cs:35,6) {$+12.9$};
  \node[font=\small] at (axis cs:35,7) {$+9.8$};
  \node[font=\small] at (axis cs:35,8) {$+14.6$};
  \node[font=\small] at (axis cs:35,9) {$+19.5$};
  \node[anchor=east, font=\small] at ([xshift=-1.15cm]axis cs:-13,2) {Kimi-K2.5};
  \node[anchor=east, font=\small] at ([xshift=-1.15cm]axis cs:-13,5) {DeepSeek-V4};
  \node[anchor=east, font=\small] at ([xshift=-1.15cm]axis cs:-13,8) {GPT-5.4-mini};
\end{groupplot}
\coordinate (rfMid) at ($(current bounding box.west)!0.5!(current bounding box.east)$);
\node[anchor=north, font=\small] at ([yshift=-0.42cm]rfMid |- group c1r1.south) {(a) Assertion generation, $+R$ against $C$};
\node[anchor=north, font=\small] at ([yshift=-0.42cm]rfMid |- group c1r2.south) {(b) Stimulus generation, each condition against $C$};
\end{tikzpicture}
    \caption{Change in macro-F1 (percentage points, $\Delta F_1$) from the contract baseline ($C$) when adding the reference root cause ($+R$), the reference assertion ($+A$) or both ($+R+A$), decomposed by outcome transition.}
    \label{fig:reference_assistance}
\end{figure}
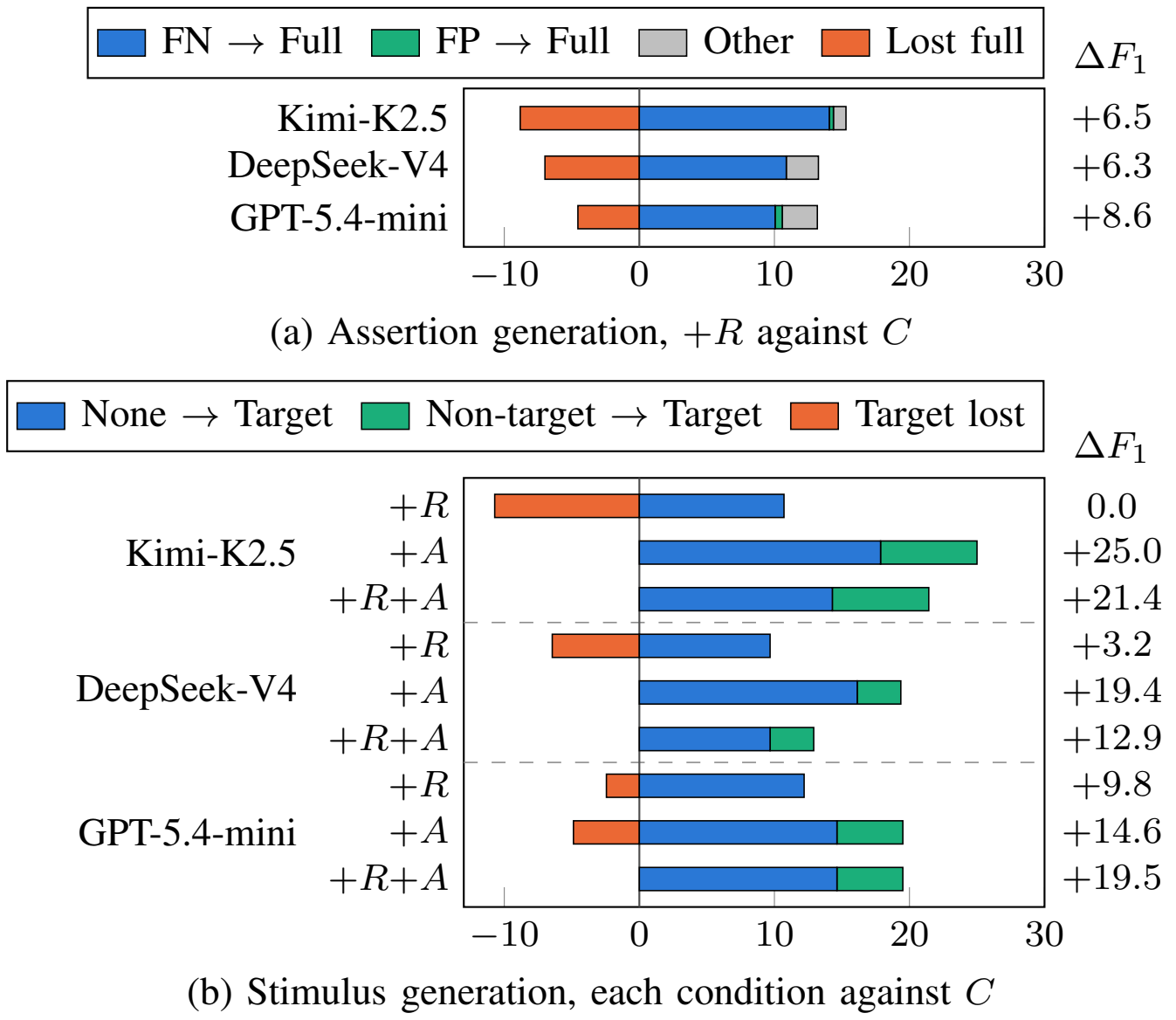

Linked references also allow controlled guidance experiments by supplying one ground-truth reference as input to another task.
We evaluate Kimi-K2.5, DeepSeek-V4 and GPT-5.4-mini by augmenting the bug contract ($C$) with the reference root cause ($+R$), the reference assertion ($+A$) or both ($+R+A$), omitting $+A$ for assertion generation since it directly reveals the target check.
Within each model and task, we evaluate on the intersection of bugs with valid outputs across all tested conditions (56, 62 and 82 bugs for stimulus generation on Kimi-K2.5, DeepSeek-V4 and GPT-5.4-mini, respectively).
\figref{fig:reference_assistance} decomposes the net macro-F1 change ($\Delta F_1$, in percentage points) by outcome transition.

\bheading{Assertion generation.}
Providing the root cause ($+R$) mainly recovers silent assertions (\figref{fig:reference_assistance}a): transitions from FN to $F_1=1$ contribute +10.1--14.1 points, compared with +0.0--0.5 points from FP to $F_1=1$ and +0.9--2.6 points from partial-score (\emph{Other}) changes.
However, regressions on previously perfect assertions (\emph{Lost full}, $-$4.6 to $-$8.8 points, partly reflecting single-run variance) offset part of these gains, leaving net improvements of +6.3--8.6 points (+6.5, +6.3 and +8.6 across the three models).

\bheading{Stimulus generation.}
Adding the root cause alone ($+R$, \figref{fig:reference_assistance}b) yields modest, inconsistent net changes of 0.0 to +9.8 points (0.0, +3.2 and +9.8, or net gains of 0, 2 and 8 bugs), as newly lost targets offset new hits.
Conversely, adding the reference assertion ($+A$) delivers substantial net gains of +14.6--25.0 points (+25.0, +19.4 and +14.6, or 14, 12 and 12 bugs), including +3.2--7.1 points from redirecting stimuli that previously triggered only non-target bugs.
Because the reference assertion also serves as the simulation oracle, it explicitly specifies the microarchitectural signal values that the stimulus must reach.
Combining both ($+R+A$) yields +12.9--21.4 points over $C$ (+21.4, +12.9 and +19.5), underperforming $+A$ alone on Kimi-K2.5 and DeepSeek-V4 while exceeding it on GPT-5.4-mini.

\takeaway{Knowing which signal conditions to observe guides stimulus generation far more effectively than knowing where the buggy lines reside.}

\section{Conclusion}
\label{sec:conclusion}

\sysname benchmarks LLM agents across RTL bug analysis by linking mutually validated root-cause statements, assertions and stimuli on 130 bugs across six processor and SoC repositories, complemented by static and functional comprehension probes.
Evaluating seven tool-augmented agents reveals strong local module comprehension alongside sharp degradation in cross-module signal tracing, statement-level fault localization and executable stimulus synthesis.
Crucially, per-bug performance correlates weakly across localization, assertion generation and stimulus generation, while reference assertions guide stimulus synthesis far more effectively than root-cause lines, demonstrating that end-to-end debugging benchmarks must evaluate each reasoning stage explicitly.

\bheading{Discussion and future work.}
Although the underlying RTL and public bug reports may appear in pretraining data, our newly constructed assertions and stimuli, together with modest empirical scores, suggest that memorization alone is insufficient.
Moreover, our baseline intentionally omits compilers and simulators to isolate intrinsic RTL reasoning; integrating execution feedback and tracing how cross-module comprehension errors propagate to bug analysis and repair are promising directions for future work.

\bibliographystyle{IEEEtran}
\bibliography{bib}

\end{document}